\pdfoutput=1
\documentclass[journal]{IEEEtran}

\usepackage{amsmath,amssymb,amsfonts}
\usepackage{graphicx}
\usepackage{booktabs}
\usepackage{array}
\usepackage{xcolor}
\usepackage{tikz}
\usetikzlibrary{positioning,arrows.meta,fit,backgrounds,calc}
\usepackage[caption=false,font=footnotesize]{subfig}
\usepackage{cite}
\usepackage[hidelinks]{hyperref}
\usepackage{orcidlink}
\newcommand{\OleeORCID}{0009-0007-8279-4463}
\newcommand{\IslamORCID}{0000-0003-0197-5857}

\definecolor{cblue}{HTML}{1F5C99}
\definecolor{cred}{HTML}{C0392B}
\definecolor{cgreen}{HTML}{2E8B57}
\definecolor{corange}{HTML}{E08A1E}
\definecolor{cgray}{HTML}{5D6D7E}
\newcommand{\uvec}{\mathbf{u}}

\newcommand{\Imag}{\mathrm{Im}}

\newcommand{\NsixteenSAGain}{0.26}
\newcommand{\NsixteenSACI}{0.08}

\newcommand{\NsixteenSALost}{1.31}
\newcommand{\NsixteenSAPos}{5}
\newcommand{\NsixteenIDXGain}{-0.02}
\newcommand{\NsixteenIDXCI}{0.10}

\newcommand{\NsixteenMLPGain}{0.02}
\newcommand{\NsixteenMLPCI}{0.05}

\newcommand{\ScratchGain}{0.19}
\newcommand{\ScratchCI}{0.10}
\newcommand{\ScratchPos}{3}

\newcommand{\NsixteenWhittleLost}{1.65}

\newcommand{\NsixteenPrivDiff}{0.80}
\newcommand{\NsixteenNullGain}{1.39}
\newcommand{\NsixteenGapFrac}{32}
\newcommand{\NsixteenLostReduction}{20}

\newcommand{\NsixteenRollGain}{0.07}
\newcommand{\NsixteenRollCI}{0.11}

\newcommand{\NsixteenSAvsRoll}{0.19}
\newcommand{\NsixteenSAvsRollCI}{0.08}
\newcommand{\NsixteenSAvsRollPos}{5}
\newcommand{\NsixteenRollFortyGain}{0.01}
\newcommand{\NsixteenRollFortyCI}{0.11}
\newcommand{\CxRollEightGain}{-0.11}
\newcommand{\CxRollEightCI}{0.09}
\newcommand{\CxSAEightGain}{-0.08}
\newcommand{\CxSAEightCI}{0.02}

\newcommand{\CxSAEightLost}{1.39}
\newcommand{\CxWEightLost}{1.25}

\newcommand{\CxRRAheadEight}{0.11}

\newcommand{\CxRollSixteenGain}{-0.18}
\newcommand{\CxRollSixteenCI}{0.15}
\newcommand{\CxSASixteenGain}{0.25}
\newcommand{\CxSASixteenCI}{0.09}
\newcommand{\CxSASixteenPos}{3}
\newcommand{\CxSASixteenLost}{2.25}
\newcommand{\CxWSixteenLost}{2.35}

\newcommand{\LoadGainEight}{0.06}
\newcommand{\LoadCIEight}{0.03}

\newcommand{\PrivGapEight}{0.21}
\newcommand{\PctWEight}{93}

\newcommand{\LoadGainTwelve}{0.15}

\newcommand{\LoadGainTwenty}{0.17}
\newcommand{\LoadCITwenty}{0.10}

\newcommand{\PrivGapTwenty}{1.28}
\newcommand{\PctWTwenty}{88}

\newcommand{\LoadPosHigh}{15}

\newcommand{\NeesTuned}{1.44}
\newcommand{\LatPolicy}{0.12}
\newcommand{\LatWhittle}{0.04}
\newcommand{\LatFrame}{120}



\begin{document}

\title{Detection-Aware Beam Scheduling for Multi-Target Tracking in Phased-Array Radar Using Whittle-Index-Initialized Reinforcement Learning}
\author{Riajul~Karim~Chowdhury,
Ahnaf~Rashid~Olee\,\orcidlink{\OleeORCID},
and~Md.~Asiful~Islam\,\orcidlink{\IslamORCID}%
\thanks{(Corresponding author: Md.~Asiful~Islam.)}%
\thanks{The authors are with the Department of Electrical and Electronic
Engineering, Bangladesh University of Engineering and Technology (BUET),
Dhaka 1000, Bangladesh (e-mail: maislam@eee.buet.ac.bd).}}
\markboth{}{}
\maketitle

\begin{abstract}
A single-beam phased-array radar that tracks multiple targets must select one
track to update at each dwell. A dwell may fail when the target lies in a
low-gain direction, is at long range, or is poorly localized by its track, and
repeated failures cause the track to be lost. We formulate dwell scheduling as
a restless multi-armed bandit and derive a detection-aware Whittle index, in
which the success probability of each dwell is computed from the element
pattern, the radar equation, the monopulse pointing error implied by the track
covariance, and the detector; indexability is verified numerically. We then
initialize a permutation-equivariant set-attention scheduler by imitation of
the index and refine it with proximal policy optimization (PPO). All
schedulers are evaluated in a receiver-level simulation with in-phase and
quadrature (I/Q) monopulse measurements, and in a second scenario that adds
range--Doppler processing, clutter, data association, Swerling~I targets, and
mutual coupling. With 16 targets, the set-attention scheduler loses
\NsixteenLostReduction\% fewer tracks than the detection-aware index, and all 15
policies trained for 12--20 targets hold more targets in track than the index.
In the second scenario with 16 targets, it holds \CxSASixteenGain{} more targets
than the index. Neither per-track networks nor rollout on the index reproduces
this gain, which indicates that it arises from interactions between tracks.
\end{abstract}


\section{Introduction}
\IEEEPARstart{I}{n} a multifunction phased-array radar, resource management
divides the timeline among search, tracking and other
tasks~\cite{vankeuk1993phased,charlish2020development}.
Electronic steering moves the beam within microseconds, so in multi-target
tracking the binding constraint is the number of track dwells per second: a
dwell spent on one target is unavailable to the others, and the radar must
decide which track to update next. In cognitive radar this decision is the
action stage of the perception--action cycle~\cite{haykin2006cognitive}.

The uncertainty of a track grows while it is not observed and decreases when it
is, and only one track can be updated per dwell. The scheduling problem is
therefore a restless multi-armed bandit~\cite{whittle1988restless}. In its
Whittle-index solution, each track receives a priority that reflects the value
of measuring it now, and the sensor serves the track with the highest priority.
Index policies of this kind have been developed for radar target
tracking~\cite{krishnamurthy2001hmm,lascala2006restless,ninomora2009multitarget}
and for scheduling Kalman-filter
measurements~\cite{leny2011scheduling,dance2019optimal}, and for beam
scheduling in phased-array radar networks~\cite{hao2024nonmyopic,hao2024sarsa}.
These policies assume that every dwell on the selected track returns a
measurement~\cite{lascala2006restless,ninomora2009multitarget,leny2011scheduling,dance2019optimal,hao2024nonmyopic,hao2024sarsa}.
In a phased array this assumption does not hold. The element pattern reduces the gain toward the edge of the field of
view, the signal-to-noise ratio (SNR) falls with range, and a stale estimate
points the beam away from the target. A dwell without a detection leaves the
uncertainty unreduced, and repeated misses delete the track.

Learning-based radar schedulers have allocated power across simultaneous
beams~\cite{shi2021multibeam}, adapted transmit and receive
parameters~\cite{huang2024parameter}, scheduled search and track
directions~\cite{ewers2025multitarget}, and scheduled multifunction-radar tasks
by tree search~\cite{shaghaghi2018mcts}. These schedulers were
compared with heuristic or fixed schedules, so it is often unclear how much
learning adds to the classical theory. Where an index policy is the
benchmark~\cite{hao2024sarsa}, learning estimates the index when the transition
model is unknown and approaches it without exceeding it.
Table~\ref{tab:related} summarizes these differences.

We consider single-beam multi-target tracking with an electronically steered
array (ESA) and maximize the number of targets kept in track for a fixed
track-dwell budget, when the outcome of each dwell is governed by the array and
receiver model. Unlike the studies above, we score each dwell by its detection
probability, which depends on the scan loss of the element pattern and on the
pointing error implied by the track covariance, and we use the resulting index
as the baseline that a learned scheduler must improve on. Our contributions are
as follows.
\begin{enumerate}
\item We derive a detection-aware Whittle index whose dwell-success probability
is computed from the element pattern, the radar equation, the monopulse pointing
error implied by the track covariance, and the detector, with deletion of a track
after repeated misses (Section~\ref{sec:problem}). Indexability is verified
numerically over the operating grid.
\item We propose a permutation-equivariant set-attention scheduler
(Section~\ref{sec:policy}) that applies self-attention to the set of tracks. It
is equivariant to track relabeling, none of its parameters depends on the number
of tracks, and it is initialized by imitation of the index before refinement
with reinforcement learning.
\item We show that the set-attention scheduler improves on the index when the dwell
budget saturates (12 or more targets in our scenarios) and performs close to it
with eight. Ablations with per-track and flat networks that receive the same
inputs indicate that the gain comes from interactions between tracks, which an
index policy cannot represent because it scores each track independently.
\end{enumerate}
We evaluate all schedulers in a receiver-level simulation
(Sections~\ref{sec:model} and~\ref{sec:tracker}) with I/Q monopulse, square-law
detection and a tracker verified for statistical consistency with the normalized
estimation error squared (NEES), and in a second scenario with range--Doppler
processing, clutter, data association, Swerling~I targets and mutual coupling.

\begin{table}[b]
\centering
\caption{Comparison With Index-Based and Learned Multi-Target Radar Schedulers}
\label{tab:related}
\footnotesize
\setlength{\tabcolsep}{2.5pt}
\renewcommand{\arraystretch}{1.1}
\begin{tabular}{@{}l>{\raggedright}p{2.85cm}>{\raggedright}p{1.95cm}>{\raggedright\arraybackslash}p{1.9cm}@{}}
\toprule
Work & Method & Dwell can fail & Strongest baseline\\
\midrule
\cite{krishnamurthy2001hmm} & Gittins index, HMM arms & noisy observation & myopic rules\\
\cite{lascala2006restless,ninomora2009multitarget} & Whittle / MP index & no & myopic rules\\
\cite{leny2011scheduling,dance2019optimal} & Whittle index (Kalman) & no & --\\
\cite{hao2024nonmyopic} & bandit index (radar network) & no & myopic rules\\
\cite{hao2024sarsa} & Sarsa/Q-learned index$^\ast$ & no & Whittle index\\
\cite{shi2021multibeam} & DDPG + recurrent net$^\ast$ & no & fixed allocation\\
\cite{huang2024parameter} & DDQN + LSTM + attention$^\ast$ & no & fixed parameters\\
\cite{ewers2025multitarget} & GRU + self-attention$^\ast$ & no & heuristic\\
\cite{shaghaghi2018mcts} & tree search + policy net$^\ast$ & no & heuristic\\
\textbf{Ours} & \textbf{index + equivariant attention$^\ast$} & \textbf{$P_d$ with scan loss and pointing error} & \textbf{Whittle index, rollout}\\
\bottomrule
\end{tabular}\\[2pt]
\parbox{\columnwidth}{\footnotesize $^\ast$Learned policy.}
\end{table}

\section{System Model}\label{sec:model}
\subsection{Array, Element Pattern, and Beamforming}
\begin{figure*}[t]
\centering
\includegraphics[width=\textwidth]{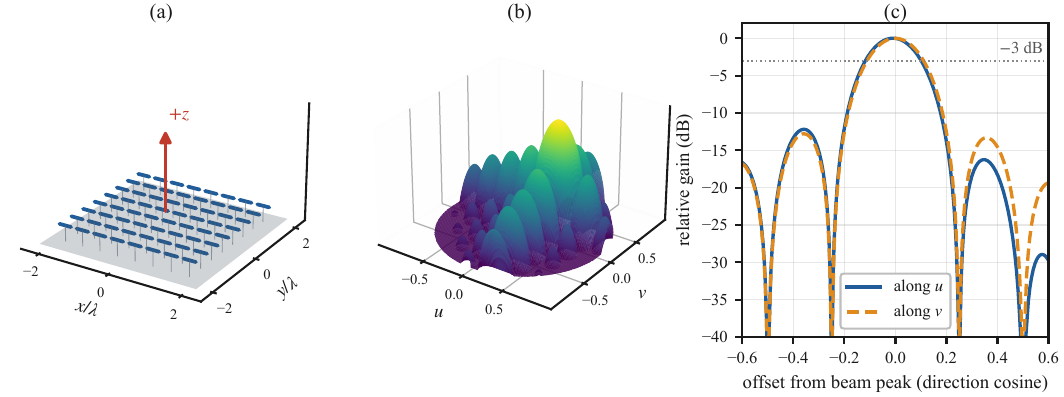}
\caption{Antenna model. (a) $8\times8$ array of $x$-oriented half-wave dipoles
with $\lambda/2$ spacing at $h=\lambda/4$ above a ground plane. (b) Realized
power pattern $|\mathbf w^{\mathsf H}\mathbf a(\uvec)|^2G_e(\uvec)$ over the
visible region of the $(u,v)$ plane for a beam steered to $\uvec_b=(0.3,0.2)$;
the vertical axis spans $-40$ to $0$~dB relative to the peak. (c) Cuts through
the peak along $u$ and $v$. The $-3$~dB width along $u$ is 0.22, and the
sidelobe asymmetry comes from the element pattern.}
\label{fig:array}
\end{figure*}

The radar is an $N_x\times N_y$ uniform planar array ($N=N_xN_y=64$, element
spacing $\lambda/2$, $f_c=10$~GHz) in the $xy$-plane with boresight along $+z$.
Directions are expressed in direction cosines $\uvec=(u,v)$,
$u=\sin\theta\cos\phi$, $v=\sin\theta\sin\phi$, and the array manifold is
\begin{equation}
[\mathbf{a}(\uvec)]_n=\exp\!\big(jk(x_nu+y_nv)\big),\qquad k=2\pi/\lambda .
\label{eq:manifold}
\end{equation}
Each element is a half-wave dipole parallel to $x$ at height $h=\lambda/4$
above a ground plane; by image theory its voltage pattern is
\begin{equation}
e(\theta,\phi)=\frac{1}{C_e}\left|\frac{\cos\!\big(\tfrac{\pi}{2}\cos\psi\big)}{\sin\psi}\right|
\big|2\sin(kh\cos\theta)\big|,
\label{eq:element}
\end{equation}
where $\cos\psi=\sin\theta\cos\phi$ and $C_e$ normalizes the forward-hemisphere
peak to one. A beam steered to $\uvec_b$ uses unit-norm conjugate-phase
weights $\mathbf{w}=\mathbf{a}(\uvec_b)/\sqrt{N}$, so that
$\mathbf w^{\mathsf H}\mathbf a(\uvec)$ peaks at $\uvec=\uvec_b$.
Fig.~\ref{fig:array} shows the array and the realized pattern of a steered
beam. The element power gain $G_e=e^2$ acts as a scan loss that steering cannot
remove. It falls through $-10$~dB at $\theta\approx59^\circ$ in the E-plane, so
a target that drifts toward the edge of the field of view returns about 10~dB
less power near $59^\circ$, wherever the beam points.

\subsection{I/Q Monopulse Measurement}
The receiver forms one sum and two difference channels by splitting the aperture
into halves along $x$ and along $y$, with sign masks $m_{x,n}=\mathrm{sgn}(x_n)$
and $m_{y,n}=\mathrm{sgn}(y_n)$. For a target at $\uvec$ with complex
amplitude $\alpha$, the normalized channel outputs are
\begin{equation}
\begin{aligned}
s&=\tfrac{\alpha}{\sqrt N}\,\mathbf{w}^{\mathsf H}\mathbf{a}(\uvec)\,e(\uvec)+n_s,\\
d_x&=\tfrac{\alpha}{\sqrt N}\,(\mathbf{w}\odot\mathbf{m}_x)^{\mathsf H}\mathbf{a}(\uvec)\,e(\uvec)+n_x,
\end{aligned}
\label{eq:channels}
\end{equation}
and $d_y$ likewise, where $e(\uvec)$ is \eqref{eq:element} in the target
direction and $n_s,n_x,n_y\sim\mathcal{CN}(0,1/\mathrm{SNR}_0)$ are independent
because the three weight vectors are mutually orthogonal. $\mathrm{SNR}_0$ is the
single-dwell SNR of an isotropic-element array at boresight, so the realized SNR
is $\mathrm{SNR}=\mathrm{SNR}_0|s|^2$.

The two halves of a uniform planar array are identical subarrays whose phase
centers are $D_x=N_x\lambda/4$ apart. Their common subarray factor cancels in the
ratio, and in the absence of noise
\begin{equation}
\frac{d_x}{s}=j\tan\!\big(\kappa_x\,\Delta u\big),\qquad
\kappa_x=\frac{\pi D_x}{\lambda},\quad \Delta u=u-u_b,
\label{eq:ratio}
\end{equation}
where $\kappa_x=2\pi$ for the present array. The angle information is carried
by the quadrature component~\cite{sherman2011monopulse}, and the discriminant is
inverted exactly,
\begin{equation}
\widehat{\Delta u}=\frac{1}{\kappa_x}\arctan\frac{\Imag\{d_xs^*\}}{|s|^2},
\label{eq:invert}
\end{equation}
and likewise for $\widehat{\Delta v}$. Linearizing \eqref{eq:invert} about the
noise-free ratio gives the angle variance used by the tracker,
\begin{equation}
\sigma^2_{\Delta u}=\frac{1}{2\kappa_x^2\,\mathrm{SNR}},\qquad
\sigma^2_{\Delta v}=\frac{1}{2\kappa_y^2\,\mathrm{SNR}},
\label{eq:crlb}
\end{equation}
which matches the empirical spread of \eqref{eq:invert} within 3\% at 26~dB.

\subsection{Detection}
A dwell yields a detection when the square-law statistic of the noisy sum channel
exceeds a threshold set for false-alarm probability $P_{\mathrm{fa}}$:
$\mathrm{SNR}_0|s|^2\geq\eta$, $\eta=-\ln P_{\mathrm{fa}}$. For a
non-fluctuating target this gives
$P_d=Q_1\big(\sqrt{2\,\overline{\mathrm{SNR}}},\sqrt{2\eta}\big)$ with $Q_1$ the
Marcum $Q$-function; in the range--Doppler--angle scenario the target amplitude is
drawn $\alpha\sim\mathcal{CN}(0,1)$ independently per dwell (Swerling~I), giving
$P_d=P_{\mathrm{fa}}^{1/(1+\overline{\mathrm{SNR}})}$. Both are derived from
\eqref{eq:channels}; neither is assumed separately. When the beam points at a track
estimate with pointing error $\boldsymbol{\delta}$ (direction cosines), the mean
SNR is
\begin{equation}
\begin{gathered}
\overline{\mathrm{SNR}}=\mathrm{SNR}_{\mathrm{arm}}\,G_{\mathrm{af}}(\boldsymbol\delta),\\
G_{\mathrm{af}}(\boldsymbol\delta)=\prod_{c\in\{x,y\}}\left[\frac{\sin(N_c\pi\delta_c/2)}{N_c\sin(\pi\delta_c/2)}\right]^{2},
\end{gathered}
\label{eq:snr_point}
\end{equation}
where $\mathrm{SNR}_{\mathrm{arm}}=\mathrm{SNR}_0G_e(\uvec)$ in the angle-only
scenario and $\mathrm{SNR}_{\mathrm{arm}}=\mathrm{SNR}_{\mathrm{ref}}G_e(\uvec)(R_{\mathrm{ref}}/R)^4$
in the range--Doppler--angle scenario.

\subsection{Target Dynamics and Radar Timeline}
Each target follows the Singer model~\cite{singer1970estimating} in Cartesian
coordinates (Table~\ref{tab:params}), with acceleration limited to 70~m/s$^2$. The radar timeline is divided into frames of $T_f=0.12$~s. Each
frame contains one track dwell; the remainder of the frame is reserved for
volume search and is outside the scheduler's control. A cyclic schedule revisits each of $N=8$--$20$ targets every 1--2.4~s, the
regime in which the schedule determines how many tracks survive.

\section{Tracking and Track Management}\label{sec:tracker}
All schedulers use the same tracker, so the methods differ only in the
schedule.

\subsection{Direction-Cosine Kalman Filter Bank}
Track $i$ has state $\mathbf{x}_i=[u_i,\dot u_i,v_i,\dot v_i]^{\mathsf T}$ with
constant-velocity dynamics
\begin{equation}
\begin{gathered}
\mathbf{x}_i^{t+1}=\boldsymbol{\Phi}\mathbf{x}_i^{t}+\mathbf{w}_i^t,\quad
\mathbf{w}_i^t\sim\mathcal N(\mathbf 0,\mathbf Q),\\
\boldsymbol{\Phi}=\mathbf{I}_2\otimes\begin{bmatrix}1&T_f\\0&1\end{bmatrix},\quad
\mathbf{Q}=q\,\mathbf{I}_2\otimes\begin{bmatrix}T_f^4/4&T_f^3/2\\T_f^3/2&T_f^2\end{bmatrix}.
\end{gathered}
\label{eq:kf_dyn}
\end{equation}
All tracks are predicted every frame. If track $i$ is illuminated and detected,
the beam was pointed at its prediction $\hat\uvec_i$ and the measurement
$\mathbf{z}_i=\hat\uvec_i+(\widehat{\Delta u},\widehat{\Delta v})$ updates it with
$\mathbf{G}=\mathbf{I}_2\otimes[1\;0]$ and
$\mathbf{R}_i=\mathrm{diag}(\sigma^2_{\Delta u},\sigma^2_{\Delta v})$ from
\eqref{eq:crlb} at the measured SNR (Joseph-form update).

The intensity $q=0.003$~s$^{-4}$ was chosen from the NEES of the position, whose expectation is 2 for a consistent
filter. With irregular revisit intervals the filter is slightly conservative at
every age (mean NEES \NeesTuned). Under a cyclic schedule, tracks that coast for
nine frames or more are overconfident (mean NEES 3.2 for 9--16 frames and 5.6
beyond). At $N\geq16$ the cyclic revisit interval reaches this range, so
$\sigma(\tau)$ in Section~\ref{sec:problem} understates the error of the oldest
tracks. A larger $q$ removes this only by making short coasts strongly
conservative (mean NEES 0.6--0.8 at $q=0.02$).

\subsection{Track Deletion}
A track whose illumination produces no detection accumulates a consecutive-miss
count $m_i$; a detection resets it, and the track is deleted when $m_i=M=3$.
Deleted tracks return to the search function and are not re-acquired within
the 18-s episode. A
target is counted as \emph{lost} once its track is deleted or its true angular
error exceeds $25^\circ$, and as \emph{held} at a frame when its true angular
error is at most $\epsilon_{\mathrm{lock}}=5^\circ$ ($\approx0.4$ half-power
beamwidths).

\subsection{Range--Doppler--Angle Scenario: PDA Tracker}
In the second scenario each dwell measures $\mathbf{z}=[u,v,R,\dot R]$. The angle
block is the filter above and a second constant-velocity block tracks
$(R,\dot R)$. Clutter adds a Poisson number of false detections (mean 2.5 per
dwell) uniformly in the validation region, and association uses parametric
probabilistic data association (PDA)~\cite{barshalom2001estimation} with gate
probability $P_G=0.99$. The association weights $\beta_\ell$, and the
probability $\beta_0$ that no gated detection is the target, are computed from
the joint four-dimensional innovation and shared by both blocks. Mutual coupling perturbs the received manifold,
$\mathbf a\leftarrow\mathbf C\mathbf a$, while the beamformer and
\eqref{eq:invert} assume the ideal one; the resulting angle bias
(RMS $2.7\times10^{-3}$ at $-12$~dB coupling) is absorbed by a calibration term
$\sigma_{\mathrm{cal}}^2=10^{-4}$ added to $\mathbf R$, which brings the median
angle NEES to 1.5 against the 2-DOF median of 1.39.

\section{The Scheduling Problem}\label{sec:problem}
\subsection{POMDP Formulation}
The decision at frame $t$ is which live track receives the dwell,
$a_t\in\mathcal L_t=\{i: \text{track } i \text{ not deleted}\}$. The hidden state
comprises the true target kinematics; the scheduler acts on the tracker's
belief, which is summarized per track by
\begin{equation}
\begin{aligned}
\mathbf f_i=\big[&\hat u_i,\hat v_i,\hat{\dot u}_i,\hat{\dot v}_i,\log\bar\sigma_i,\tau_i,\\
&\hat G_{e,i},\hat\rho_i,m_i/M,\mathbf 1[i\in\mathcal L_t]\big],
\end{aligned}
\label{eq:features}
\end{equation}
with $\bar\sigma_i=\sqrt{\mathrm{tr}(\mathbf P_{i,\mathrm{pos}})/2}$, $\tau_i$ the
frames since the last detection, $\hat G_{e,i}=G_e(\hat\uvec_i)$, and
$\hat\rho_i$ the predicted detection probability of a dwell \eqref{eq:rho}; the
range--Doppler--angle scenario adds $(\hat R_i,\hat{\dot R}_i)$ and the last
association ambiguity $\beta_{0,i}$. No true state enters $\mathbf f_i$. The
scheduler maximizes
\begin{equation}
\begin{gathered}
J(\pi)=\mathbb E_\pi\Big[\sum_{t=0}^{T-1}\gamma^t r_t\Big],\\
r_t=\frac{1}{N}\sum_{i=1}^{N}\mathbf 1\big[\epsilon_i^{t+1}\le\epsilon_{\mathrm{lock}}\big]-\zeta\,n^{t+1}_{\mathrm{new\,lost}},
\end{gathered}
\label{eq:objective}
\end{equation}
where $\epsilon_i$ is the true angular error, $\zeta=0.5$ penalizes each newly
lost target, and $\gamma$ is the discount factor. The reward uses true errors and
is therefore available only in simulation; it defines the objective but is never
an input to any scheduler.

\subsection{Restless-Bandit Structure and the Whittle Index}
\begin{figure*}[t]
\centering
\includegraphics[width=0.92\textwidth]{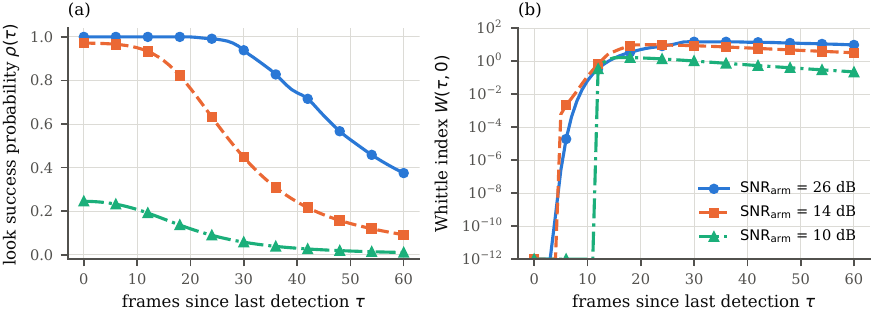}
\caption{Detection-aware Whittle index (tables computed for $N=16$, which sets the
post-update covariance $\mathbf P^{+}$). (a) Probability that a dwell detects the
target, $\rho(\tau)$ in \eqref{eq:rho}, versus frames since the last detection,
for three on-axis SNRs. (b) The resulting index $W(\tau,0)$, which increases with
the age of the track but saturates at a lower level for tracks that are hard to
measure.}
\label{fig:whittle}
\end{figure*}

Each track is an arm whose state evolves whether or not it is illuminated, and
exactly one arm is activated per frame: a restless multi-armed
bandit~\cite{whittle1988restless,lascala2006restless}. Because the tracker is
linear-Gaussian between detections, the position variance of an arm is a
deterministic function of the frames $\tau$ since its last detection,
\begin{equation}
\sigma^2(\tau)=\tfrac12\,\mathrm{tr}\Big[\Big(\boldsymbol\Phi^{\tau}\mathbf P^{+}\boldsymbol\Phi^{\tau\mathsf T}
+\sum_{k<\tau}\boldsymbol\Phi^{k}\mathbf Q\boldsymbol\Phi^{k\mathsf T}\Big)_{\mathrm{pos}}\Big],
\label{eq:sigma_tau}
\end{equation}
where $\mathbf P^{+}$ is the post-update covariance, taken as the steady state
of a track updated every $N$ frames at $\mathrm{SNR}_0$; this is the only way the
index depends on $N$. We therefore model arm $i$ by the state
$(\tau,m)\in\{0,\dots,\bar T\}\times\{0,\dots,M-1\}$ plus an absorbing deleted
state $\mathcal D$:
\begin{itemize}
\item passive: $(\tau,m)\to(\tau+1,m)$;
\item active: $(\tau,m)\to(0,0)$ with probability $\rho(\tau)$, otherwise
$(\tau+1,m+1)$, and $(\tau,M-1)\to\mathcal D$ on a miss;
\item cost per frame: $c(\tau)=\Pr\{\|\boldsymbol\delta\|>\epsilon_u\}
=\exp\!\big(-\epsilon_u^2/2\sigma^2(\tau)\big)$ (Rayleigh tail), with the lock
threshold expressed in direction cosines, $\epsilon_u=\sin\epsilon_{\mathrm{lock}}$
(exact at boresight and slightly optimistic off boresight, where an angular error maps to a smaller direction-cosine error), and $c(\mathcal D)=1$.
\end{itemize}
The success probability of a dwell is the detection probability averaged over the
pointing error implied by the track covariance,
\begin{equation}
\rho(\tau)=\mathbb E_{\boldsymbol\delta\sim\mathcal N(\mathbf 0,\sigma^2(\tau)\mathbf I)}
\Big[P_d\big(\mathrm{SNR}_{\mathrm{arm}}\,G_{\mathrm{af}}(\boldsymbol\delta)\big)\Big],
\label{eq:rho}
\end{equation}
so arms differ through $\mathrm{SNR}_{\mathrm{arm}}$: a track predicted to lie
in low element gain, or far away in the range--Doppler--angle scenario, has a low
$\rho$. With a subsidy $\mu$ for passivity, the single-arm Bellman equation is
\begin{multline}
V_\mu(\tau,m)=c(\tau)+\min\Big\{-\mu+\gamma V_\mu(\tau{+}1,m),\\
\gamma\big[\rho(\tau)V_\mu(0,0)+(1-\rho(\tau))V_\mu(\tau{+}1,m{+}1)\big]\Big\},
\label{eq:bellman}
\end{multline}
with $V_\mu(\cdot,M)\equiv V_\mu(\mathcal D)=1/(1-\gamma)$. The arm is
\emph{indexable} if the set of states in which passivity is optimal grows
monotonically with $\mu$, and the Whittle index $W(\tau,m)$ is the subsidy at
which both actions are optimal. We solve \eqref{eq:bellman} by value iteration over a
logarithmic grid of $\mu$, verify that the passive set is nested in $\mu$ for
every state and every $\mathrm{SNR}_{\mathrm{arm}}$ on a 2-dB grid from $-6$ to
$44$~dB (no violations), and read $W$ at the zero crossing of the action gap. The tables are computed offline; at run time each
live track is mapped to $(\tau,m)$, its index is read from the table of its
predicted $\mathrm{SNR}_{\mathrm{arm}}$, and the track with the largest index is
illuminated. Using the nominal $\mathrm{SNR}_0$ for every arm
gives the homogeneous Whittle index; using each track's predicted
$\mathrm{SNR}_{\mathrm{arm}}$ gives the detection-aware index.
Fig.~\ref{fig:whittle} shows the effect of detectability on the index. At
14~dB the success probability of a dwell halves after about 28 frames, and at
10~dB the index remains below that of a well-measured track at every age.

\begin{figure*}[t]
\centering
\includegraphics[width=\textwidth]{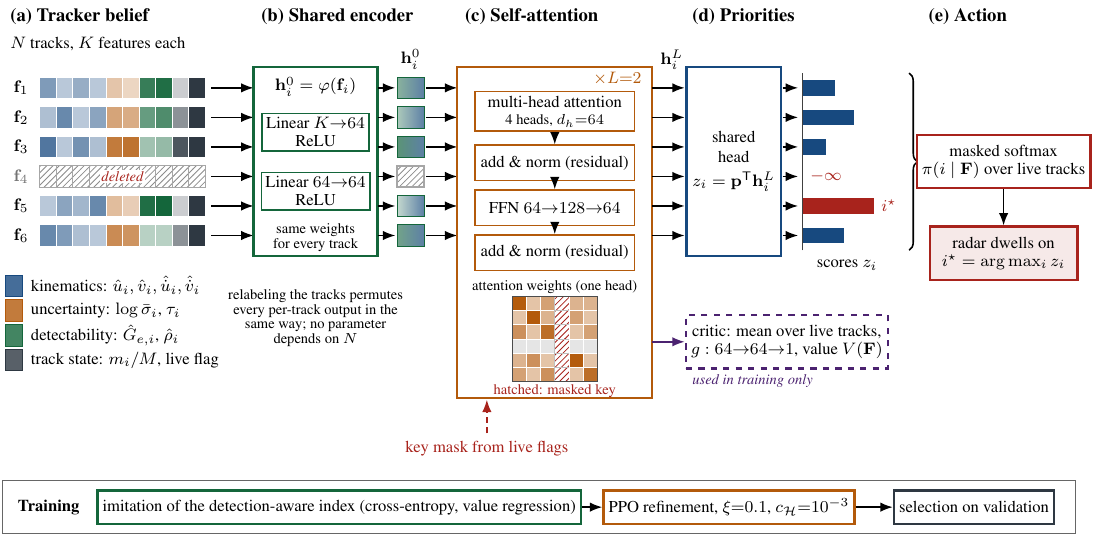}
\caption{Permutation-equivariant scheduling policy. (a) Belief features
$\mathbf f_i$ \eqref{eq:features} per track ($K=10$ angle-only, 13
range--Doppler--angle). (b) Shared encoder. (c) $L=2$ transformer layers; keys of
deleted tracks are masked, and the pooled critic is used only in training.
(d) Shared head, one priority $z_i$ per track. (e) Dwell on the live track with
the largest priority. Bottom: training. Values are illustrative.}
\label{fig:arch}
\end{figure*}

\section{Permutation-Equivariant Scheduling Policy}\label{sec:policy}
Fig.~\ref{fig:arch} summarizes the policy and its training. The tracker labels
tracks arbitrarily, so the scheduler should depend on the set of tracks and not
on their order, for any number of tracks.

\subsection{Architecture}
The input is the feature matrix
$\mathbf F=[\mathbf f_1,\dots,\mathbf f_N]^{\mathsf T}\in\mathbb R^{N\times K}$,
whose rows are the features \eqref{eq:features}, together with the live
indicator $\mathbf m\in\{0,1\}^{N}$, $m_i=\mathbf 1[i\in\mathcal L]$. A shared
encoder maps each row to an embedding of width $d_h$,
\begin{equation}
\mathbf h_i^{0}=\varphi(\mathbf f_i)
=\mathrm{ReLU}\big(\mathbf W_2\,\mathrm{ReLU}(\mathbf W_1\mathbf f_i+\mathbf b_1)+\mathbf b_2\big),
\label{eq:enc}
\end{equation}
and $\mathbf H^{0}\in\mathbb R^{N\times d_h}$ stacks the embeddings as rows.
Each of the $L$ layers that follow applies masked multi-head
self-attention~\cite{vaswani2017attention} with $n_a$ heads of width
$d_a=d_h/n_a$. For head $k$ of a layer with input $\mathbf H$, the attention
logits and weights are
\begin{align}
\mathbf E_k(\mathbf H,\mathbf m)&=\frac{1}{\sqrt{d_a}}\,
\mathbf H\mathbf W_k^{\mathrm q}\big(\mathbf H\mathbf W_k^{\mathrm k}\big)^{\mathsf T}
+\mathbf 1_N\boldsymbol\omega(\mathbf m)^{\mathsf T},\label{eq:logits}\\
\big[\mathbf A_k\big]_{ij}&=\frac{\exp\big([\mathbf E_k]_{ij}\big)}
{\sum_{l=1}^{N}\exp\big([\mathbf E_k]_{il}\big)},\label{eq:attw}
\end{align}
where $\omega_j=0$ if $m_j=1$ and $\omega_j=-\infty$ otherwise, so that no
track attends to a deleted track. Bias terms of the projections are omitted from
\eqref{eq:logits} and \eqref{eq:layer}; they add the same vector to every row and
do not affect the argument below. The layer computes
\begin{equation}
\begin{aligned}
\mathrm{MHA}(\mathbf H)&=\big[\mathbf A_1\mathbf H\mathbf W_1^{\mathrm v},\,\dots,\,
\mathbf A_{n_a}\mathbf H\mathbf W_{n_a}^{\mathrm v}\big]\,\mathbf W^{\mathrm o},\\
\mathbf H'&=\mathrm{LN}\big(\mathbf H+\mathrm{MHA}(\mathbf H)\big),\\
\mathbf H^{+}&=\mathrm{LN}\big(\mathbf H'+\mathrm{FFN}(\mathbf H')\big),
\end{aligned}
\label{eq:layer}
\end{equation}
where $\mathbf H^{+}$ is the input of the next layer, FFN is a two-layer
perceptron of width $2d_h$, and LN is layer normalization; both are applied to
each row separately with shared parameters, and no positional encoding is used.
After $L$ layers a shared linear head scores each track, and the policy and the
value function are
\begin{align}
z_i&=\mathbf p^{\mathsf T}\mathbf h_i^{L}+b_p,\label{eq:score}\\
\pi(i\mid\mathbf F)&=\frac{m_i\,e^{z_i}}{\sum_{k=1}^{N}m_k\,e^{z_k}},\label{eq:policy}\\
V(\mathbf F)&=g\bigg(\frac{\mathbf H^{L\mathsf T}\mathbf m}{\mathbf 1_N^{\mathsf T}\mathbf m}\bigg),\label{eq:value}
\end{align}
where $g$ is a two-layer perceptron. In operation the radar illuminates
$i^\star=\arg\max_{i:\,m_i=1} z_i$. With $d_h=64$, $n_a=4$ and $L=2$ the network has $7.6\times10^{4}$ parameters. We call this policy the
set-attention scheduler.

\subsection{Permutation Equivariance}
A permutation $\sigma$ of $\{1,\dots,N\}$ relabels the tracks. Its permutation
matrix $\boldsymbol\Pi\in\{0,1\}^{N\times N}$ has $[\boldsymbol\Pi]_{\sigma(i)\,i}=1$,
so row $\sigma(i)$ of $\boldsymbol\Pi\mathbf F$ is $\mathbf f_i^{\mathsf T}$ and
$(\boldsymbol\Pi\mathbf m)_{\sigma(i)}=m_i$. The relabeled input is
$(\boldsymbol\Pi\mathbf F,\boldsymbol\Pi\mathbf m)$. We write
$\mathbf H^{L}(\mathbf F)$, $\pi(\cdot\mid\mathbf F)$ and $V(\mathbf F)$ with the
dependence on $\mathbf m$ left implicit.

\newtheorem{proposition}{Proposition}
\begin{proposition}\label{prop:equiv}
Let $N\geq1$, and let $\mathbf m$ contain at least one live track. For every
permutation $\sigma$ with matrix $\boldsymbol\Pi$,
\begin{align}
\mathbf H^{L}(\boldsymbol\Pi\mathbf F)&=\boldsymbol\Pi\,\mathbf H^{L}(\mathbf F),\label{eq:prop_a}\\
\pi\big(\sigma(i)\mid\boldsymbol\Pi\mathbf F\big)&=\pi(i\mid\mathbf F),\qquad i=1,\dots,N,\label{eq:prop_b}\\
V(\boldsymbol\Pi\mathbf F)&=V(\mathbf F).\label{eq:prop_c}
\end{align}
If the live maximizer $i^\star$ of $z$ is unique, relabeling maps it from
$i^\star$ to $\sigma(i^\star)$. No parameter of the network depends on $N$.
\end{proposition}

\begin{IEEEproof}
We use $\boldsymbol\Pi^{\mathsf T}\boldsymbol\Pi=\mathbf I_N$ and
$\boldsymbol\Pi\mathbf 1_N=\boldsymbol\Pi^{\mathsf T}\mathbf 1_N=\mathbf 1_N$.

\emph{Step 1 (row-wise maps).} If $\Psi(\mathbf X)$ applies a map $\psi$ to every
row of $\mathbf X$, then $\Psi(\boldsymbol\Pi\mathbf X)=\boldsymbol\Pi\,\Psi(\mathbf X)$,
because row $\sigma(i)$ of $\boldsymbol\Pi\mathbf X$ is row $i$ of $\mathbf X$.
This covers the encoder \eqref{eq:enc}, FFN, LN and the score \eqref{eq:score}.
Right multiplication and addition also commute with $\boldsymbol\Pi$.

\emph{Step 2 (masked attention).} Since $\boldsymbol\omega$ is defined entrywise,
$\boldsymbol\omega(\boldsymbol\Pi\mathbf m)=\boldsymbol\Pi\boldsymbol\omega(\mathbf m)$,
and $\mathbf 1_N(\boldsymbol\Pi\boldsymbol\omega)^{\mathsf T}
=\boldsymbol\Pi\mathbf 1_N\boldsymbol\omega^{\mathsf T}\boldsymbol\Pi^{\mathsf T}$.
Substituting in \eqref{eq:logits},
\begin{equation}
\mathbf E_k(\boldsymbol\Pi\mathbf H,\boldsymbol\Pi\mathbf m)
=\boldsymbol\Pi\,\mathbf E_k(\mathbf H,\mathbf m)\,\boldsymbol\Pi^{\mathsf T}.
\label{eq:logits_perm}
\end{equation}
Entry $(\sigma(i),\sigma(j))$ of \eqref{eq:logits_perm} is $[\mathbf E_k]_{ij}$,
and the normalizing sum in \eqref{eq:attw} for row $\sigma(i)$ contains the same
terms as for row $i$; it is finite and positive because at least one key is live
and masked entries contribute $e^{-\infty}=0$. Hence
$\mathbf A_k(\boldsymbol\Pi\mathbf H,\boldsymbol\Pi\mathbf m)
=\boldsymbol\Pi\mathbf A_k\boldsymbol\Pi^{\mathsf T}$, and head $k$ returns
$\boldsymbol\Pi\mathbf A_k\boldsymbol\Pi^{\mathsf T}\boldsymbol\Pi\mathbf H\mathbf W_k^{\mathrm v}
=\boldsymbol\Pi\mathbf A_k\mathbf H\mathbf W_k^{\mathrm v}$. Concatenation acts
on columns and $\mathbf W^{\mathrm o}$ multiplies from the right, so
$\mathrm{MHA}(\boldsymbol\Pi\mathbf H)=\boldsymbol\Pi\,\mathrm{MHA}(\mathbf H)$.

\emph{Step 3 (layers).} $\mathbf H^0$ is row-wise, and each line of
\eqref{eq:layer} composes the operations of Steps 1 and 2, so induction over the
$L$ layers gives \eqref{eq:prop_a}.

\emph{Step 4 (policy and action).} By \eqref{eq:prop_a} and \eqref{eq:score},
$z_{\sigma(i)}(\boldsymbol\Pi\mathbf F)=z_i(\mathbf F)$, and
$(\boldsymbol\Pi\mathbf m)_{\sigma(i)}=m_i$. The numerator of \eqref{eq:policy}
for track $\sigma(i)$ of the relabeled input therefore equals that for track $i$,
and the denominator is the same sum reordered, which proves \eqref{eq:prop_b};
the live maximizer of $z$ moves from $i^\star$ to $\sigma(i^\star)$.

\emph{Step 5 (value).}
$(\boldsymbol\Pi\mathbf H^{L})^{\mathsf T}\boldsymbol\Pi\mathbf m=\mathbf H^{L\mathsf T}\mathbf m$
and $\mathbf 1_N^{\mathsf T}\boldsymbol\Pi\mathbf m
=(\boldsymbol\Pi^{\mathsf T}\mathbf 1_N)^{\mathsf T}\mathbf m=\mathbf 1_N^{\mathsf T}\mathbf m$,
so the pooled embedding in \eqref{eq:value} is unchanged, which proves
\eqref{eq:prop_c}. Finally, no parameter dimension involves $N$ (e.g.,
$\mathbf W_k^{\mathrm q}\in\mathbb R^{d_h\times d_a}$), and every operation is
defined for any number of rows.
\end{IEEEproof}

If every track is deleted, no action has an effect; the mask is then removed
and the proposition holds with $\mathbf m=\mathbf 1_N$.

The features \eqref{eq:features} contain every quantity from which the index is
computed ($\tau_i$, $m_i$, $\hat G_{e,i}$ and $\hat\rho_i$), so removing the
attention layers ($L=0$) gives a per-track network,
$z_i=\mathbf p^{\mathsf T}\varphi(\mathbf f_i)$, that can represent the index
exactly: a \emph{learned index policy}. It isolates cross-track interaction,
because it has the index's information but scores each track alone. A flat MLP over the concatenated features, with the same action mask,
isolates the value of the set structure. A decision costs
$\mathcal O(N^2d_h+Nd_h^2)$ operations, \LatPolicy~ms on one CPU core at $N=16$,
against \LatWhittle~ms for the index look-up and a \LatFrame~ms radar frame.

\subsection{Training}
Training from a random initialization spends much early experience in states
that a competent scheduler does not visit, and a poor decision shows only when
the deletion rule acts several frames later. We therefore initialize the policy
by imitating the detection-aware index, following the
supervised-then-reinforcement-learning approach of~\cite{silver2016mastering}. The index is run on 300
training episodes; the scores are fitted to its choices by cross-entropy and the
value head to the discounted returns of those episodes,
\begin{equation}
\mathcal L_{\mathrm{IL}}=-\mathbb E\big[\log\pi(a^{\mathrm W}\mid\mathbf F)\big]
+\frac{1}{2\,\mathrm{Var}[G]}\,\mathbb E\big[(V(\mathbf F)-G)^2\big],
\label{eq:il}
\end{equation}
where $a^{\mathrm W}$ is the index's action and $G$ the return. The imitated
policy is then refined with proximal policy optimization
(PPO)~\cite{schulman2017proximal}, with clip range $\xi$, entropy weight
$c_{\mathcal H}$ and generalized advantage estimates; a small learning rate and
clip range let refinement start from the index's level of performance. For
comparison the same network is also trained from a random initialization with
the larger step sizes of Table~\ref{tab:params}. In every case the evaluated
policy is selected on a separate set of validation episodes.

\section{Experimental Setup}\label{sec:setup}
\subsection{Scenarios}
Table~\ref{tab:params} lists the parameters. In the \emph{angle-only} scenario
targets start at 3--8~km range and 0.3--5~km altitude within $60^\circ$ of
boresight, and many drift into low element gain during an episode of 150 frames
(18~s). The \emph{range--Doppler--angle} scenario adds range and range-rate
measurements, radar-equation SNR, Swerling~I fluctuation, clutter and mutual
coupling. To prevent overfitting to one operating point, each
episode draws SNR ($-2$ to $+4$~dB), clutter rate ($\times0.5$--$1.3$), coupling
($\pm3$~dB) and measurement noise ($\times0.8$--$1.3$) around nominal. All schedulers are evaluated on
the same randomized episodes.

\begin{table}[t]
\centering
\caption{Simulation and Learning Settings}
\label{tab:params}
\footnotesize
\setlength{\tabcolsep}{3pt}
\resizebox{\columnwidth}{!}{%
\begin{tabular}{@{}ll@{}}
\toprule
Array & $8\times8$, $\lambda/2$, 10~GHz, dipoles at $h=\lambda/4$\\
Frame / episode & $T_f=0.12$~s, one track dwell per frame / 150 frames\\
Targets & Singer, $\sigma_a=45$~m/s$^2$, $\tau_m=1.5$~s, $\le400$~m/s\\
Angle-only sensing & $\mathrm{SNR}_0=26$~dB, $P_{\mathrm{fa}}=10^{-6}$, non-fluctuating\\
Range--Doppler--angle & $\mathrm{SNR}_{\mathrm{ref}}=34$~dB at 5~km, $P_{\mathrm{fa}}=10^{-4}$, Swerling I\\
 & clutter 2.5/dwell, coupling $-12$~dB, $\sigma_R=15$~m, $\sigma_{\dot R}=4$~m/s\\
Tracker & CV in $(u,v)$, $q=0.003$~s$^{-4}$; deletion after $M=3$ misses\\
Metrics & held: error $\le5^\circ$; lost: deleted or error $>25^\circ$\\
Objective & $\gamma=0.995$, deletion penalty $\zeta=0.5$\\
Policy network & $d_h=64$, 4 heads, $L=2$ layers, $7.6\times10^4$ parameters\\
Imitation & 300 episodes ($4.5\times10^4$ decisions), 30 epochs, Adam $10^{-3}$\\
PPO (refine / random) & lr $10^{-4}$/$5\times10^{-4}$, $\xi=0.1$/$0.2$, $c_{\mathcal H}=10^{-3}$/$5\times10^{-3}$, $2$/$6\times10^6$ frames\\
PPO, common & GAE 0.95, 512-frame rollouts, minibatch 2048, 10 epochs\\
\bottomrule
\end{tabular}}
\end{table}

\subsection{Baselines}
\emph{Round-robin} cycles over live tracks. \emph{Max-covariance} illuminates the
track with the largest position variance, the van Keuk--Blackman
rule~\cite{vankeuk1993phased} for one dwell per frame. \emph{Information-gain greedy}
maximizes the expected reduction in $\log\det\mathbf P$ weighted by $\rho$.
The \emph{homogeneous Whittle index} uses \eqref{eq:bellman} with the nominal SNR
for every arm, and the \emph{detection-aware Whittle index} uses each track's
predicted $\mathrm{SNR}_{\mathrm{arm}}$. \emph{Rollout} is one-step
lookahead with the detection-aware index as base
policy~\cite{bertsekas2019reinforcement}: for each candidate track it simulates
20 frames of all tracks on the index's arm model of Section~\ref{sec:problem},
with the candidate illuminated first and the index choosing afterwards (64
futures, common random numbers, no true state), and illuminates the candidate
with the largest expected number of targets held.
\emph{Privileged greedy} reads the true target directions and refreshes the
recoverable, measurable track with the largest true error; it is a reference, not an upper bound.

\subsection{Evaluation Protocol}
Every scheduler is run on the \emph{same} 100 held-out test episodes, and we
report the per-episode difference from the detection-aware index. Learned
schedulers are trained five times independently (three times for the
range--Doppler--angle scenario at $N=16$ and from a random start), each run
contributing the policy that is best on 20 validation episodes; we report the
mean over these policies and a 95\% $t$ interval across them. Targets held is the mean, over frames, of the number of targets whose true
angular error is at most $5^\circ$; lost counts targets lost by the end of the
episode; RMS error is computed over targets that are not lost, so precision is
not confounded with track loss.

\section{Numerical Results}\label{sec:results}
\subsection{Classical Schedulers}
Table~\ref{tab:main} lists the results with $N=16$ targets. Among the classical
schedulers, the largest effect is whether the detection probability of a dwell is
modeled. The homogeneous index, max-covariance and round-robin spend dwells on
tracks that are predicted to lie in low element gain; each miss counts toward
deletion, and these schedulers lose 4.9 to 6.2 tracks per episode. The
detection-aware index defers such tracks while they are hard to measure, loses
\NsixteenWhittleLost{} tracks, and holds \NsixteenNullGain{} more targets than the
homogeneous index. Information-gain greedy performs worst, because it keeps
re-observing well-tracked targets whose detection probability is high. The
detection-aware index is the best non-privileged classical scheduler at every
load. It holds \PctWEight\% of the targets at $N=8$ and \PctWTwenty\% at $N=20$,
and its gap to the privileged reference grows from \PrivGapEight{} to
\PrivGapTwenty{} targets over the same range.

\begin{table}[t]
\centering
\caption{Angle-Only Scenario, $N=16$: 100 Paired Held-Out Episodes}
\label{tab:main}
\footnotesize
\setlength{\tabcolsep}{2.5pt}
\resizebox{\columnwidth}{!}{%
\begin{tabular}{@{}lcccc@{}}
\toprule
Scheduler & Held $\uparrow$ & $\Delta$ vs.\ index & Lost $\downarrow$ & RMS ($^\circ$)\\
\midrule
\multicolumn{5}{@{}l}{\emph{Classical schedulers}}\\
Round-robin & $13.43\pm0.15$ & $-0.95$ & $4.86$ & $3.45$\\
Max-covariance & $12.88\pm0.17$ & $-1.50$ & $6.23$ & $3.08$\\
Information-gain greedy & $9.10\pm0.09$ & $-5.29$ & $6.66$ & $8.46$\\
Whittle index, homogeneous & $12.99\pm0.16$ & $-1.39$ & $6.19$ & $3.04$\\
Whittle index, detection-aware & $14.39\pm0.11$ & --- & $1.65$ & $3.32$\\
Rollout on the index (20-frame lookahead) & $14.45$ & $+0.07\pm0.11$ & $1.61$ & $3.24$\\
\multicolumn{5}{@{}l}{\emph{Learned schedulers (5 independently trained policies each)}}\\
Set-attention (ours) & $\mathbf{14.64}$ & $\mathbf{+0.26\pm0.08}$ & $1.31$ & $3.35$\\
Per-track learned index & $14.37$ & $-0.02\pm0.10$ & $1.79$ & $3.39$\\
Flat MLP & $14.41$ & $+0.02\pm0.05$ & $1.69$ & $3.59$\\
Set-attention, random initialization (3) & $14.58$ & $+0.19\pm0.10$ & $1.51$ & $3.35$\\
\midrule
Privileged greedy (true errors) & $15.18\pm0.07$ & $+0.80$ & $0.62$ & $2.55$\\
 
\bottomrule
\end{tabular}}\\[2pt]
\parbox{\columnwidth}{\footnotesize $\pm$: 95\% interval over episodes
(classical, rollout) or across trained policies of the paired difference
(learned).}
\end{table}

\subsection{Set-Attention Scheduler Versus the Index}
The set-attention scheduler loses \NsixteenSALost{} tracks per episode, against
\NsixteenWhittleLost{} for the detection-aware index (\NsixteenLostReduction\%
fewer), and holds $\NsixteenSAGain\pm\NsixteenSACI$ more targets
(Table~\ref{tab:main}). All \NsixteenSAPos{} independently trained policies improve
on the index. The privileged reference is \NsixteenPrivDiff{} targets above the
index, so the set-attention scheduler recovers about \NsixteenGapFrac\% of that gap.

Neither the per-track learned index ($L=0$,
$\NsixteenIDXGain\pm\NsixteenIDXCI$) nor the flat MLP
($\NsixteenMLPGain\pm\NsixteenMLPCI$) improves on the index. Both start from the
same imitation of the index and receive every quantity from which the index is
computed; what they lack is a mechanism that conditions the priority of one
track on the others. Rollout on the index accounts
for the other tracks, but only through the independent-arm model of the index; it
gains $\NsixteenRollGain\pm\NsixteenRollCI$, and a 40-frame horizon gives
$\NsixteenRollFortyGain\pm\NsixteenRollFortyCI$. The set-attention scheduler is
$\NsixteenSAvsRoll\pm\NsixteenSAvsRollCI$ targets ahead of rollout, and all
\NsixteenSAvsRollPos{} policies are ahead. During refinement only the set-attention
scheduler rises above the index; the per-track and flat networks drift below it.
The gain does not require imitation: the same network trained from a random
initialization holds $\ScratchGain\pm\ScratchCI$ more targets than the index
(\ScratchPos{} of 3 policies positive), though it needs three times as many
training frames.

\subsection{Dependence on Load}
\begin{figure}[t]
\centering
\includegraphics[width=\columnwidth,trim=214 0 0 10,clip]{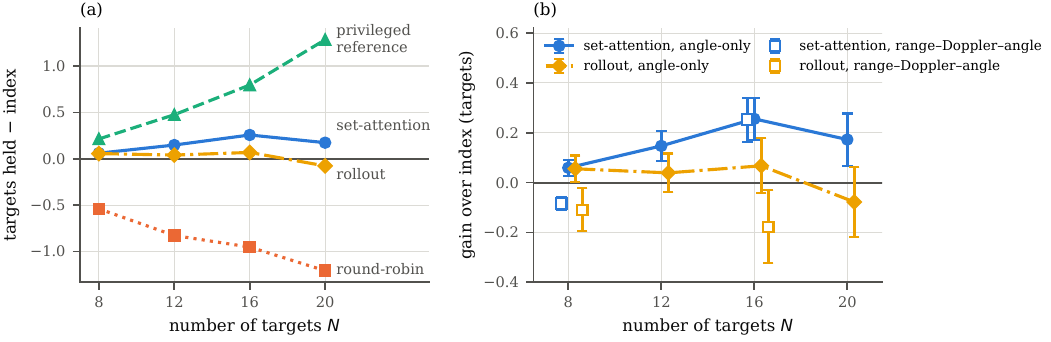}
\caption{Gain over the detection-aware index with 95\% intervals versus load.
The set-attention scheduler improves on the index from $N=12$ upward, while rollout
on the index stays close to it. Filled markers: angle-only scenario; open
markers: range--Doppler--angle scenario.}
\label{fig:load}
\end{figure}
Fig.~\ref{fig:load} repeats the comparison with five policies trained at each
load, on 100 paired episodes per load. At $N=8$ the learned gain is small
($+\LoadGainEight\pm\LoadCIEight$); the index is within \PrivGapEight{} targets
of the privileged reference, and rollout gains the same amount. From $N=12$ to
$N=20$ the gain lies between $+\LoadGainTwelve$ and $+\NsixteenSAGain$, all
\LoadPosHigh{} trained policies at these loads improve on the index, and rollout
stays within $\pm0.1$ of it. The gain does not increase monotonically with load:
at $N=20$ it is $+\LoadGainTwenty\pm\LoadCITwenty$, less than at $N=16$. A scheduler trained at $N=16$ and run unchanged at $N=12$ gains
$+0.13\pm0.07$ and is statistically indistinguishable from the index at $N\le8$, but does not
improve on it at $N=20$; a single scheduler trained across $N\in[4,20]$ gains
less at every load than one trained at that load.

\subsection{Range--Doppler--Angle Scenario}
Table~\ref{tab:complex} gives the second scenario. With $N=8$ the
detection-aware index is again the best classical scheduler, \CxRRAheadEight{}
targets ahead of round-robin. The set-attention scheduler is slightly below it
($\CxSAEightGain\pm\CxSAEightCI$, with \CxSAEightLost{} tracks lost against
\CxWEightLost{}), and so is rollout ($\CxRollEightGain\pm\CxRollEightCI$). The
privileged greedy reference performs worst in this scenario: with Swerling~I
fluctuation and clutter, a large true error no longer indicates that a dwell will
succeed. With $N=16$ the outcome follows the angle-only scenario. The set-attention
scheduler holds $\CxSASixteenGain\pm\CxSASixteenCI$ more targets than the index
(\CxSASixteenPos{} of 3 policies positive) and loses fewer tracks
(\CxSASixteenLost{} against \CxWSixteenLost{}), whereas rollout falls below the
index ($\CxRollSixteenGain\pm\CxRollSixteenCI$).

\begin{table}[t]
\centering
\caption{Range--Doppler--Angle Scenario: 100 Paired Held-Out Episodes per Load}
\label{tab:complex}
\footnotesize
\setlength{\tabcolsep}{2.5pt}
\resizebox{\columnwidth}{!}{%
\begin{tabular}{@{}lcccc@{}}
\toprule
Scheduler & Held $\uparrow$ & $\Delta$ vs.\ index & Lost $\downarrow$ & RMS ($^\circ$)\\
\midrule
\multicolumn{5}{@{}l}{\emph{$N=8$}}\\
Round-robin & $6.09\pm0.16$ & $-0.11$ & $1.04$ & $5.36$\\
Max-covariance & $5.79\pm0.16$ & $-0.41$ & $2.00$ & $5.42$\\
Whittle index, homogeneous & $5.90\pm0.16$ & $-0.30$ & $1.70$ & $5.15$\\
Whittle index, detection-aware & $6.20\pm0.14$ & --- & $1.25$ & $4.79$\\
Rollout on the index (20-frame lookahead) & $6.09$ & $-0.11\pm0.09$ & $1.35$ & $4.95$\\
Set-attention (ours, 5 policies) & $6.12$ & $-0.08\pm0.02$ & $1.39$ & $4.94$\\
Flat MLP (5 policies) & $6.10$ & $-0.10\pm0.08$ & $1.26$ & $5.03$\\
Privileged greedy (true errors) & $4.24\pm0.31$ & $-1.97$ & $2.63$ & $7.82$\\
\multicolumn{5}{@{}l}{\emph{$N=16$}}\\
Round-robin & $11.54\pm0.21$ & $-0.25$ & $2.52$ & $6.01$\\
Max-covariance & $10.79\pm0.28$ & $-1.01$ & $4.23$ & $6.33$\\
Whittle index, homogeneous & $11.35\pm0.26$ & $-0.45$ & $2.59$ & $5.87$\\
Whittle index, detection-aware & $11.80\pm0.24$ & --- & $2.35$ & $5.58$\\
Rollout on the index (20-frame lookahead) & $11.62$ & $-0.18\pm0.15$ & $2.53$ & $5.67$\\
Set-attention (ours, 3 policies) & $\mathbf{12.05}$ & $\mathbf{+0.25\pm0.09}$ & $2.25$ & $5.36$\\
Privileged greedy (true errors) & $6.29\pm0.42$ & $-5.50$ & $8.32$ & $9.88$\\
 
\bottomrule
\end{tabular}}
\end{table}

\section{Discussion}\label{sec:discussion}
The index captures most of the structure of the problem, but it scores each
track as if the others will be served by the same rule. This approximation holds
when the timeline is lightly loaded and weakens as tracks compete for frames.
Rollout on the index inherits the independent-arm model. The set-attention
scheduler instead conditions the priority of each track on the other tracks, so
its gain appears where competition for the timeline is strongest, and every
independently trained policy shows it. Because a scheduler trained across loads
gains less than one trained at each load, a learned scheduler should be matched
to the expected load.

\section{Conclusion}\label{sec:conclusion}
We presented a detection-aware Whittle index for single-beam multi-target
tracking with a phased-array radar, in which the success probability of each
dwell is derived from the array and receiver models. We also presented a
permutation-equivariant scheduler initialized from this index. The index
performed best among the classical schedulers we considered. The set-attention
scheduler improved on it once the dwell budget saturated, with 12 or more
targets; at $N=16$, it lost \NsixteenLostReduction\% fewer tracks than the index.
Ablations attribute this gain to interactions between tracks, which a per-track
index cannot represent. Both schedulers suit real-time use: they need
\LatWhittle~ms (index) and \LatPolicy~ms (set-attention) per decision, far below the
\LatFrame~ms frame. Future work will validate the scheduler, so far evaluated in simulation, on a
phased-array testbed or with recorded I/Q data, and extend it to multibeam and
digital arrays and to multiple dwells per frame.

\section*{Code Availability}
The simulator, the trained schedulers and the evaluation scripts are available
from the corresponding author upon reasonable request.

\bibliographystyle{IEEEtran}
\bibliography{references}

\end{document}